\documentclass[11pt,a4paper]{article}
\usepackage{indentfirst}
\usepackage[T1]{fontenc}
\usepackage[utf8]{inputenc}
\usepackage[english]{babel}
\usepackage{ifpdf}
\usepackage{float}
\usepackage{amsmath}
\usepackage{amsfonts}
\usepackage{latexsym}
\usepackage{multicol}
\usepackage[pdftex]{graphicx}
\usepackage{tikz}
\usepackage{geometry}
\usepackage{verbatim}
\usepackage{multirow}
\usepackage{xcolor}
\usepackage{breqn}
\usepackage{footmisc}
\usepackage{authblk}

\usepackage[backend=bibtex, style=phys]{biblatex}
\newgeometry{tmargin=2cm, bmargin=2cm, lmargin=2cm, rmargin=2cm}

\makeatletter
\renewcommand*{\@fnsymbol}[1]{\ensuremath{\ifcase#1 \or * \or ** \or *** \else ****\fi}}
\makeatother

\title{Epitaxial heterostructures combining 2D and 3D chalcogenides}

\author[1]{A.~K.~Szczerba \thanks{Adam.Szczerba@fuw.edu.pl}}
\author[1]{B.~Tronowicz}
\author[1]{J.~Kucharek}
\author[1]{R.~Bożek}
\author[2]{T.~Taniguchi}
\author[3]{K.~Watanabe}
\author[1]{W.~Pacuski \thanks{Wojciech.Pacuski@fuw.edu.pl}}
\affil[1]{Institute of Experimental Physics, Faculty of Physics, University of Warsaw, Pasteura 5, 02-093 Warsaw, Poland}
             
\affil[2]{Research Center for Materials Nanoarchitectonics, National Institute for Materials Science, 1-1 Namiki, Tsukuba, 305-0044, Japan}

\affil[3]{Research Center for Electronic and Optical Materials, National Institute for Materials Science, 1-1 Namiki, Tsukuba, 305-0044, Japan}

\date{}

\begin{document}
\maketitle
\hrule width\linewidth \hfil\break

\begin{abstract}
The rapid development of two-dimensional materials and their heterostructures so far has progressed almost separately from the fabrication of three-dimensional heterostructures, such as those built from III-V or II-VI semiconductors. Combining both 2D and 3D materials into a single heterostructure, which utilizes the properties of both dimensionalities, may open a new interesting field for future applications. Therefore, the thorough investigation of junctions between these materials is necessary for a proper design of possible devices.  Here, we use a 2D hexagonal boron nitride substrate to grow the 2D transition metal dichalcogenide MoSe$_2$ by molecular beam epitaxy, on which we subsequently grow 3D chalcogenides (ZnSe and MgSe).
We perform atomic force microscopy measurements to reveal the structure of the cap and Raman spectroscopy to verify the strain on the 2D/3D junction. Using low-temperature photoluminescence, we observe changes of the emission from MoSe$_2$ induced by the cap. Specifically, emission of MoSe$_2$ capped with ZnSe is quenched, which can be mitigated by inserting MgSe between the layers. Moreover, excitons in capped MoSe$_2$ undergo energy shifts and split into up to two additional lines. Despite exciton quenching, MoSe$_2$ remains undamaged under the ZnSe cover, which is evidenced by the recovery of its emission after removing ZnSe at 800 degrees under selenium flux. 
Therefore, a ZnSe cap can be utilized to protect the MoSe$_2$ monolayer from oxidation.
\end{abstract}
\emph{Keywords}: Molecular Beam Epitaxy, Transition Metal Dichalcogenides, 2D/3D heterostructures, photoluminescence
\begin{multicols*}{2}
\section{Introduction}
Transition metal dichalcogenides (TMDs) belong to a broad family of layered 2D materials with strong covalent bonds within each layer and weak van der Waals interactions between adjacent layers \cite{Wang2012,Manzeli2017}. The possibility of obtaining one layer of atomically thin TMDs and stacking different materials together allows to produce ultra thin heterostructures, which can be used for further miniaturisation of devices \cite{geim2013}. The most widely used technique for producing such structures is to first exfoliate the layers from the bulk materials and then stack them on top of one another \cite{novoselov2004, novoselov2005}. Another route relies on growth methods, like chemical vapor deposition (CVD) \cite{Choudhury2020,Wang2021} or molecular beam epitaxy (MBE) \cite{Maurtua_2024}. With these approaches, it is possible to obtain homogeneous, wafer-scale TMD layers, avoiding the drawbacks of exfoliation. Moreover, in recent years, the optical and structural quality of grown crystals (such as MoSe$_2$ and WSe$_2$) has greatly improved, resulting in properties comparable to those of exfoliated flakes \cite{cadiz2017,Shree_2D_2019,Delhomme_APL_2019,pacuski2020}.

Despite rapidly developing field of 2D semiconductors, today's electronics is still based on classic 3D materials, like silicon, nitrides, III-V or II-VI semiconductors. The preparation and fabrication of these materials are already well developed, so it is very unlikely that 2D materials will be able to replace all device components. Therefore, when considering potential applications of 2D materials, the possibility of combining 2D and 3D materials in one heterostructure should be investigated. It was already demonstrated that 2D materials can be used as a substrate for remote epitaxy of GaAs \cite{Kim2017remote}
and a barrier for CdTe quantum well \cite{szczerba2023}, proving that heterostructures with mixed dimensionality can be obtained. The next step would be forming 2D/3D heterostructures exploiting the electronic properties of 2D material, for example a 2D/3D heterostuctre, in which TMD monolayer would be the main source of photoluminescence signal.

However, due to their negligible thickness, TMD monolayers are very sensitive to their environment. The best optical properties of TMDs are reported for material encapsulated in hexagonal boron nitride \cite{cadiz2017}. Moreover, for epitaxial growth of TMDs, hBN buffers are great for separation from the 3D substrates and improvement of optical properties \cite{pacuski2020,ludwiczak2024,Kucharek2025}. It would be beneficial to also cover the epitaxial TMDs with hBN before any contact with 3D materials. Unfortunately, growth temperature of good hBN \cite{taniguchi2007,Binder2024,Bradford2025} is too high for TMDs to remain undamaged \cite{brainard1968thermal}, therefore seeking for the other possible capping material is necessary. We propose that such a materials could be II-VI semiconductors, which should be not harmful for the TMDs: they can share the chalcogen element and can be grown at relatively low temperatures. Moreover, many II-VI semiconductors have an energy gap large enough to be transparent in the spectral region of the TMD excitons, and can be grown in the same MBE chamber as the TMDs, giving an opportunity to cover TMDs without exposing them to the air. Further, it can be a great polygone for study of interactions between 2D and 3D materials.

In this work, we study an optical properties of heterostructure containing monolayer MoSe$_2$ grown on hBN, and caped with 3D materials: ZnSe or MgSe. We compare it to previously known uncaped MoSe$_2$/hBN layers.

\section{Methods}
The growth of MoSe$_2$ and II-VI semiconductors is performed using Molecular Beam Epitaxy (MBE) model SVT-35 located at the University of Warsaw. We use electron beam evaporator for molibdenum source and low temperature effusion cells for Cd, Mg, Zn and Se. As a substrate we use silicon (100) wafer covered with 90 nm of SiO$_2$ and cutted in 10 mm$\times$10 mm coupons, at which we exfoliate high quality hBN, prepared by K. Watanabe and T. Taniguchi.  

To investigate the optical properties, we perform the low temperature photoluminescence measurements, using the optical setup built at Laboratory of Ultrafast Magnetospectroscopy (LUMS) at the University of Warsaw.  As a laser source, we use continuous work laser Cobolt Samba 100 mW with a wavelength of 532 nm. The power of the laser is moderated both by computer program Omikron and by gray filter. To focus the laser on the sample and to collect the PL signal we use an objective Nikon L Plan with magnification x100, working distance 6.5 mm and numerical aperture 0.7. The sample is mounted in the flow cryostat Janis ST-500 and cooled down with liquid helium to a temperature of 10 K. The signal is measured using a spectrometer Andor SR-500i, with the grating 600 lines/mm, connected to the CCD camera Andor DV420-FI.

We also apply Raman spectroscopy in order to study strain in our samples. The measurements are performed using commercial optical setup Renishaw with laser wavelength 532 nm.

\begin{figure}[H]
\centering
\includegraphics[width=1 \linewidth]{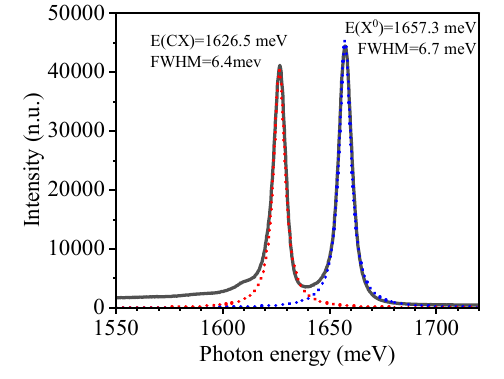}\\
\caption{Low-temperature photoluminescence spectrum of MoSe$_2$  grown by MBE on hBN (black solid line). Dotted lines represent a Lorentzian function fitted to both neutral (blue line) and charged (red line) excitons.}
$\qquad$\\
\hrule width\linewidth \hfil\break
\label{MoSe$_2$_PL}
\end{figure}

\section{Results}
\subsection{Uncapped MoSe$_2$ monolayer}

The growth of the MoSe$_2$ monolayer is realized in the following way. Firstly, we introduce the Si/SiO$_2$ substrate with exfoliated hBN into the MBE chamber and anneal it to 800 degrees in order to remove possible residues of air on the surface. Then we cool down the substrate to 300 degrees and perform the growth of monolayer MoSe$_2$. After that, we anneal the sample at 800 degrees in high selenium flux for 1 h. Low temperature photoluminescence spectrum of such a sample is shown in Figure~\ref{MoSe$_2$_PL}. There are well defined excitonic lines of charge and neutral excitons of uncapped MoSe$_2$ grown on hBN, with energy positions of 1626.5 meV and 1657.3 meV, respectively. Both excitons exhibit full width at half maximum (FWHM) below 7 meV, confirming its good quality. High intensity and well defined exciton peaks are crucial for the studies of capped MoSe$_2$ with other materials to observe changes in the signal even for decreased intensity of the PL in the heterostructures.

\subsection{ZnSe capping and removal}

\begin{figure}[H]
\centering
\includegraphics[width=1 \linewidth]{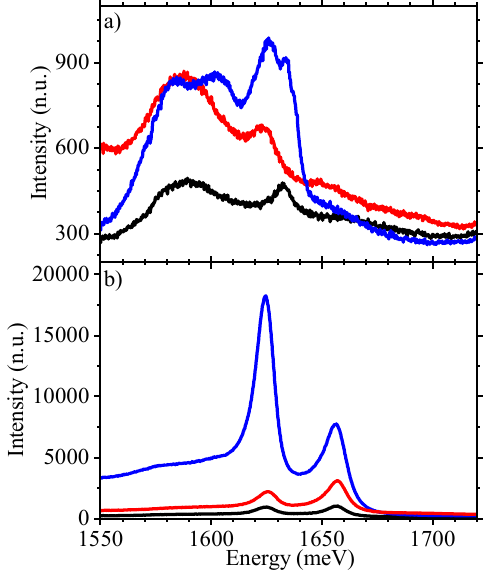}\\
\caption{Low-temperature photoluminescence spectra measured for various spots of a) MoSe$_2$ grown with ZnSe cap b) the same MoSe$_2$ sample with ZnSe removed from the surface.}
$\qquad$\\
\hrule width\linewidth \hfil\break
\label{znse_annealing}
\end{figure}

The first material we test as a cap for MoSe$_2$ is ZnSe because of its high band gap of 2.8 eV \cite{chadi1994} and stability in contact with air. We realize the growth of MoSe$_2$ monolayer as in the previous section, and directly after this we grow a 100 nm ZnSe cap at the same growth temperature of 300 degrees. The photoluminescence spectrum of this heterostructure is shown in Figure~\ref{znse_annealing}a. It is significantly different from the bare MoSe$_2$ (Figure~\ref{MoSe$_2$_PL}), exhibiting more than order of magnitude lower intensity, much broader lines and slightly different exciton energies.

To determine whether the photoluminescence of MoSe$_2$ changes due to its interaction with the ZnSe cap or as a result of damage to the monolayer during ZnSe growth, we anneal the sample at 800 degrees under a high selenium flux to remove the ZnSe cap. For such a sample, we measure low-temperature photoluminescence spectra once more, as shown in Figure~\ref{znse_annealing}b. The spectra reveal a characteristic signal of uncovered and undamaged MoSe$_2$. This finding proves that growth of ZnSe cap does not damage the MoSe$_2$. All observed optical effects: partial quenching of PL, broadening of lines and exciton energy shifts, are due to interaction of MoSe$_2$ with ZnSe. Moreover, ZnSe can be easily removed from the MoSe$_2$ surface and therefore can act as a protective layer that prevents MoSe$_2$ from oxidation. 

\subsection{Capping with various materials}

\begin{figure*}[!ht]
\centering
\includegraphics[width=1 \linewidth]{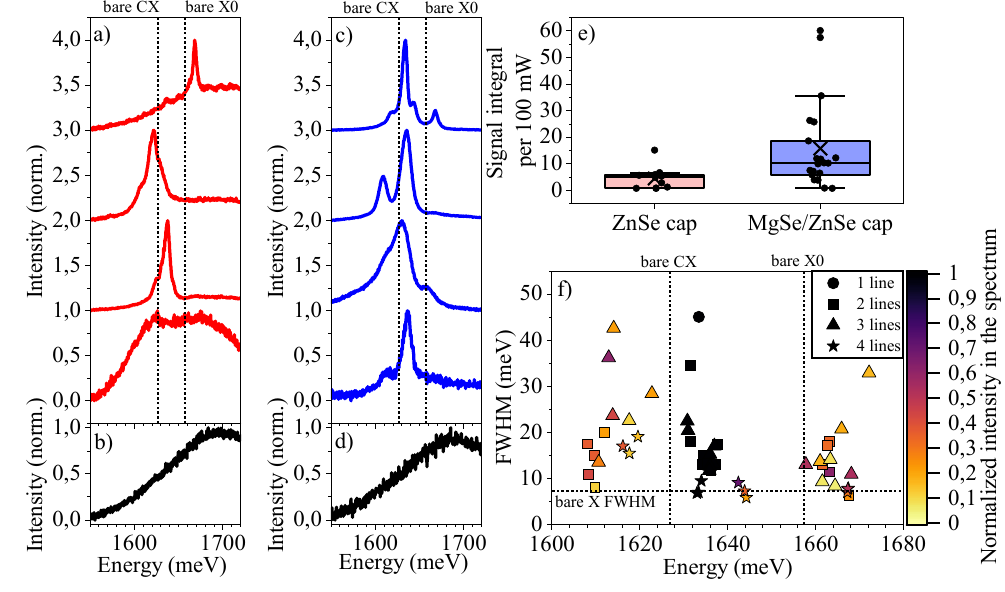}\\
\caption{a-d) Normalized low-temperature photoluminescence spectra of: a) MoSe$_2$ capped with 100 nm ZnSe, taken in various spots of the sample. Black, dotted lines indicates the energy positions of the bare MoSe$_2$ neutral and charged exciton; b) 100 nm ZnSe grown directly on hBN; c) MoSe$_2$ capped with 10 nm MgSe and 100 nm ZnSe, taken in various spots of the sample. Black, dotted lines indicates the energy positions of the bare MoSe$_2$ neutral and charged exciton; d) 10 nm MgSe and 100 nm ZnSe grown directly on hBN. e) Box plots representing statistics of the integral, calculated for 100 mW of excitation power, of all excitonic lines registered in the spectrum for MoSe$_2$ capped with ZnSe (red box) and MgSe/ZnSe (blue box). The mean value of the signal integral, marked with black 'x', are estimated to be 4.5 and 15.7, respectively. f) The distribution of FWHM and energy position of all excitonic lines observed for the MoSe$_2$ capped with MgSe/ZnSe. Shapes of the points indicate the number of identified excitonic lines within the spectrum: 1 line - circle, 2 lines - square, 3 lines - triangle, 4 lines - star. The color of the point indicate the normalized intensity of the exciton in relation to other lines in the spectrum. Dotted lines marks the energy positions and FWHM of the excitons of bare MoSe$_2$ on hBN.}
$\qquad$
\hrule width\linewidth \hfil\break
\label{panel_PL}
\end{figure*}

To check the capping effect for various materials, we choose the sample with uncapped MoSe$_2$ monolayer, which is presented in Section 3.1 and in Figure~\ref{MoSe$_2$_PL}, as this sample exhibits high PL intensity of the signal and narrow spectral lines. We reintroduce the sample back to the MBE chamber and anneal the MoSe$_2$ at 800 degrees in selenium flux, to refresh the surface. After that, we lower the temperature to 250 degrees and perform the growth of 100 nm of ZnSe. Examples of low temperature photoluminescence of such sample are shown in Figure~\ref{panel_PL}a. Similarly as in previous section, the intensity of MoSe$_2$ drastically decreases after capping it with ZnSe. Typically excitons of MoSe$_2$ can be hardly visible as a small peak that does not appear on the sample without MoSe$_2$, like is presented on the spectrum of the Figure~\ref{panel_PL}b. During the measurements, we also find several spots exhibiting stronger signal consisted of 1 to 3 lines shifted both in lower and higher energies than excitons from uncovered MoSe$_2$, however, due to their rarity, these points cannot be treated as representative.

In order to check a different capping material on the same MoSe$_2$ sample, we remove the ZnSe by high temperature annealing and grow MgSe as a new capping material. This material exhibits even higher band gap (around 3.6 eV \cite{chadi1994}), therefore, it may be a better barrier for the carriers excited in MoSe$_2$. A disadvantage of using MgSe as a capping layer is its tendency to oxidize, leading to degradation of the material. Therefore, after growing 10 nm thin layer of MgSe on top of MoSe$_2$, we cover it with 100 nm ZnSe, separating the structure from the air. In the process we obtain similar structure as studied before, but with additional layer of MgSe between ZnSe and MoSe$_2$. 

The examples of low temperature photoluminescence spectra measured on the new structure of MoSe$_2$, covered with MgSe and ZnSe, is shown in Figure~\ref{panel_PL}c, and the PL of an analogous structure of these capping materials grown directly on hBN without MoSe$_2$ is presented in Figure~\ref{panel_PL}d. Observed photoluminescence is significantly different than for bare MoSe$_2$, but also depends on the place on the sample. Signal related to MoSe$_2$ exhibits excitonic lines that are shifted both in higher and lower energies compared to the bare MoSe$_2$ on hBN, similarly to ZnSe cap. Moreover, we register between 2 and 4 excitonic lines, indicating splittings of the excitons influenced by the MgSe cap. This kind of signal cannot be observed in the region without MoSe$_2$. Simultaneously, signals from the samples without monolayer MoSe$_2$ are similar to each other, implying that the capping materials do not participate in the emission from the structure in the range of MoSe$_2$ exciton energies. These two observations suggest that we observe the signal from MoSe$_2$ and not from other compounds in the structure.

The intensity of the signal is roughly an order of magnitude lower than for bare MoSe$_2$, but is higher than for sample covered only with ZnSe. The comparison of the integrated intensity of the excitonic lines between ZnSe and MgSe/ZnSe cap is presented in Figure~\ref{panel_PL}e. The mean value of integrated intensity per 100 mW of excitation power is calculated to be 4.5 and 15.7, respectively. This observation indicates that an additional MgSe layer between MoSe$_2$ and ZnSe improves the optical properties of the structure, however, compared to bare MoSe$_2$, the signal is still significantly weaker. 

We perform multiple measurements of various points on the sample to observe the statistical properties of MoSe$_2$ covered with MgSe/ZnSe. Energy and FWHM of all registered excitonic lines are shown in Figure~\ref{panel_PL}f and can be compared to the energies and FWHM of the bare MoSe$_2$ neutral and charged exciton, marked with black dotted lines. The observed peaks exhibit different energy values in range between 1608 meV and 1672 meV, and the FWHM does not exceed 45 meV. The distribution of the peaks reveals a separate group of excitons with energies higher than the neutral exciton of MoSe$_2$, with a mean shift of +7.27 meV. The rest of the lines are located around the energy of charged exciton, however, further identification of other groups requires analysis of other quantities, like intensity and number of lines within the spectrum

The color of each point in Figure~\ref{panel_PL}f represents normalized intensity in relation to other lines in the spectrum, therefore the black points exhibit the highest intensity. We find that all of the strongest peaks from each spectra are aggregated above the energy of the charged exciton, with mean energy shift of +7.7 meV. This second group has a well defined energy range with a span of 6.9 meV and since it appears in all of the spectra, the lines from this group can be considered as typical for this sample. 

The third group is identified based on the relative position to the brightest lines in the spectrum. In lower energies, we can observe a large number of lines within a wide range of widths and energies. This group is shifted by an average of -13 meV in relation to the charged exciton and exhibits the highest mean FWHM compared to the other groups, which is approximately 20 meV. 

We have also distinguished fourth group of lines that could be observed only in spectra containing 4 lines, therefore, these peaks do not match the other groups. An example of such a spectrum is presented at the top of the graph in Figure~\ref{panel_PL}c. Observed peaks exhibit narrow widths of 7.3 meV and mean energy of 1643.5 meV, which corresponds to -13.8 meV shift in relation to the neutral exciton.

\subsection{Atomic force microscopy}

\begin{figure}[H]
\centering
\includegraphics[width=1 \linewidth]{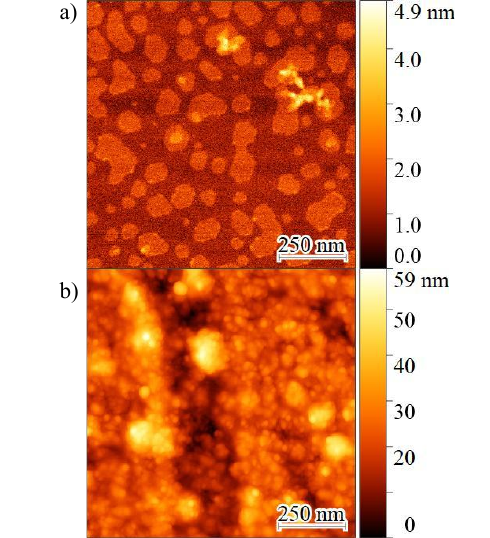}
\caption{1x1 $\mu$m AFM scans of a) MoSe$_2$ monolayer flakes grown on hBN; b) The surface of 10 nm MgSe and 100 nm ZnSe barrier grown on MoSe$_2$/hBN.}
$\qquad$\\
\hrule width\linewidth \hfil\break
\label{panel_AFM}
\end{figure}

The changes in photoluminescence at different spots on the sample can be caused by crystal structure of the capping material, which can be verified by Atomic Force Microscopy. The surface of the MoSe$_2$ grown on hBN, which is used in this experiment, is shown in Figure~\ref{panel_AFM}a. Monolayer MoSe$_2$ is grown in two-dimensional, island-like structure, with a typical size of hundreds of nanometers. This material does not form a continuous layer, however, the size of the grains is enough to obtain high-quality photoluminescence, as presented in Figure~\ref{panel_PL}a. On most of the grains, we can see no traces of formation of a second layer, which would cause quenching of photoluminescence. 

After growth of the MgSe/ZnSe cap, we obtain the surface that is presented in Figure~\ref{panel_AFM}b. The image reveals the polycrystalline structure consisted of many small grains, that together form larger objects like clusters or valleys in the material. However, even at the bottom of the valleys we can see similar grains as on the surface, as visible in Figure~\ref{panel_AFM}b. Therefore, despite its inhomogeneity, the MgSe/ZnSe cap covers the entire surface of hBN, which means that the photoluminescence signal is emitted beneath the cap.

The AFM measurements allow to study the structure of the surface, however, the most important part of the structure is near the MoSe$_2$, where the material of the barrier can interact with the capped monolayer. Nevertheless, the structure of the surface is strongly correlated with the formation of the material grown at the beginning of the covering process, therefore, MgSe laying directly on MoSe$_2$ is similarly inhomogeneous. Moreover, after comparing the bare MoSe$_2$ and the capping material, the grains of ZnSe are visibly smaller than the surface of the MoSe$_2$ islands. If such a grain would lay directly on MoSe$_2$, it could imply an inhomogeneity in the 2D material, changing the photoluminescence signal in different spots of the sample. 

\begin{figure*}[!ht]
\centering
\includegraphics[width=\textwidth]{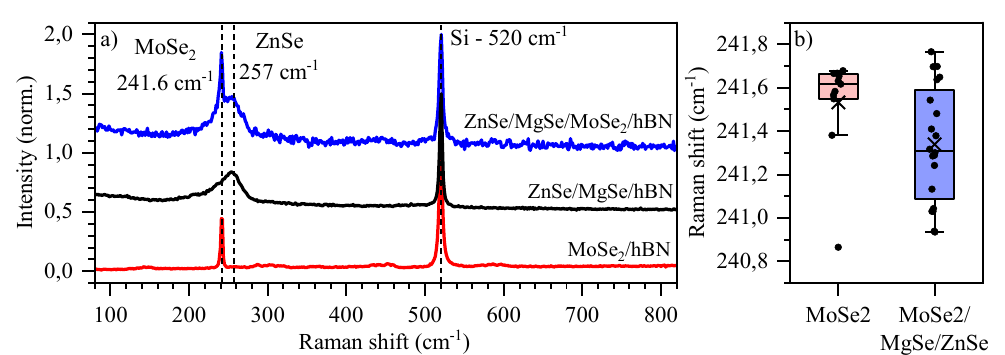}\\
\caption{a) Raman spectroscopy of MoSe$_2$ grown on hBN/SiO$_2$/Si (red), MgSe/ZnSe cap grown on hBN/SiO$_2$/Si (black) and ZnSe/MgSe cap covering MoSe$_2$, grown on hBN/SiO$_2$/Si (blue). The dotted lines mark the obtained Raman shifts of MoSe$_2$, ZnSe and Si lines, with values of 241.6 cm$^{-1}$, 257 cm$^{-1}$ and 520 cm$^{-1}$, respectively. b) Box plot representing Raman shifts of MoSe$_2$ E$_{1\text{A}}$ line without (red box) and with MgSe/ZnSe cap (blue box). The distribution of the lines is marked with black points for both samples. The mean Raman shifts of MoSe$_2$ line uncapped and covered are calculated to be 241.6 cm$^{-1}$ and 241.34 cm$^{-1}$, respectively.}
$\qquad$\\
\hrule width\textwidth \hfil\break
\label{panel_raman}
\end{figure*}

\subsection{Raman measurements}

To further investigate the interactions between MoSe$_2$ and MgSe we use Raman spectroscopy. The comparison of the Raman spectra of MoSe$_2$ covered with MgSe/ZnSe, bare MoSe$_2$ and the cap grown directly on hBN is presented in Figure~\ref{panel_raman}. All of the spectra exhibit a strong peak around 520 cm$^{-1}$, which originates from the Si  \cite{temple1973}. On the Raman spectrum of bare MoSe$_2$ on hBN, a sharp peak around 241.6 cm$^{-1}$ is visible, corresponding to the E$_{1\text{A}}$ mode of the MoSe$_2$. On the sample with only MgSe/ZnSe cap this peak is not visible, however, we observe a broad signal with a maximum around 257 cm$^{-1}$. This signal originates from the ZnSe barrier and corresponds to the 251 cm$^{-1}$ line \cite{lin1997}, which indicates the strain present inside the barrier material. The Raman spectrum of MoSe$_2$ covered with MgSe/ZnSe is the combination of signals from MoSe$_2$ and the barrier, which is another indication that MoSe$_2$ remained undamaged under the cap.

The E$_{1\text{A}}$ line of MoSe$_2$ exhibits a similar Raman shift for bare and capped MoSe$_2$. We perform multiple Raman measurements in different spots on the MoSe$_2$ samples to calculate the mean Raman shift in both samples. Box plots showing the comparison of the position of Raman shift for bare and covered MoSe$_2$ are presented in Figure~\ref{panel_raman}b. The distribution of Raman shift is broader for the capped sample, which may relate to higher inhomogeneity. Despite that, the position of the line does not change significantly between the samples. The mean Raman shift of E$_{1\text{A}}$ for bare and capped MoSe$_2$ is calculated to be 241.6 cm$^{-1}$ and 241.34 cm$^{-1}$, respectively. 

\section{Discussion}
\begin{figure*}[!ht]
\centering
\includegraphics[width=0.95 \textwidth]{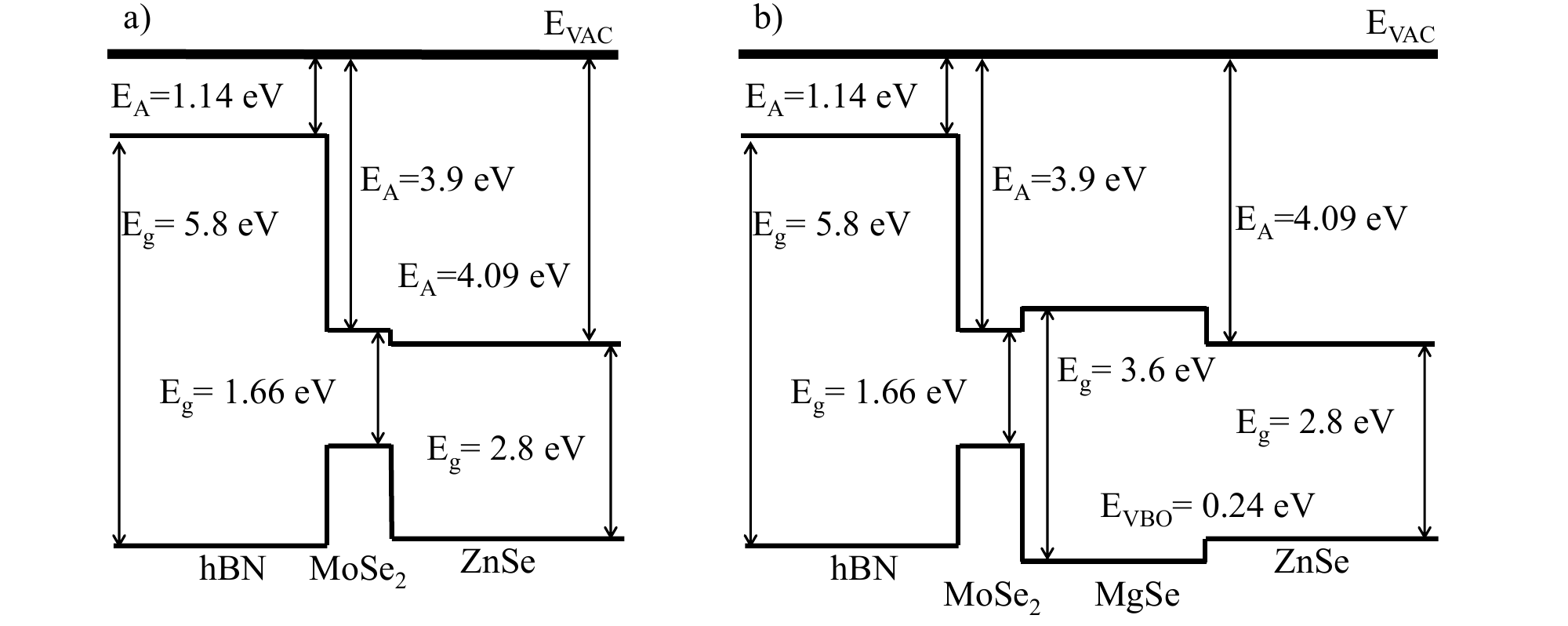}\\
\caption{a) Scheme of the band structure of ZnSe cap on MoSe$_2$/hBN. b) Scheme of the band structure of ZnSe/MgSe cap on MoSe$_2$/hBN. $E_VAC$ is a vacuum level, $E_A$ -- electron affinity, $E_g$ -- energy gap, and $E_{VBO}$ -- valence band offset of the used materials.}
$\qquad$\\
\hrule width\textwidth \hfil\break
\label{panel_band_str}
\end{figure*}

In order to explain the significant drop in PL intensity of capped MoSe$_2$, we prepare a simplified band structure, showing the extreme energy levels for the valence and conduction bands for the materials in the heterostructure. The diagram for MoSe$_2$/hBN with the ZnSe cap is shown in Figure~\ref{panel_band_str}a. The band gap of MoSe$_2$ is around 1.66 eV \cite{grzeszczyk2020}, which is much lower than for hBN (5.8 eV \cite{watanabe2004}) and ZnSe (2.8 eV \cite{chadi1994}). To check what type of heterojunction these materials are forming, we use electron affinity to determine their alignments in relation to the arbitral 'vacuum level'. Based on the literature, the electron affinity of ZnSe has been reported to range from 3.2 \cite{vilao2008} to 4.09 eV \cite{ihm1979}. Therefore, there is a possibility that ZnSe exhibits lower conduction band minima than MoSe$_2$ (3.9 eV \cite{grzeszczyk2020,kim2021}), which means that these materials will form a II-type heterojunction. Consequently, after excitation from the valence band, electrons in such a structure easily escape to the barrier material, and the photoluminescence intensity decreases. Experimental observation of PL quenching of MoSe$_2$ after capping with ZnSe indicates that the scenario of II-type heterojunction is indeed realized. 

The formation of the I-type heterostructure with MoSe$_2$ requires a barrier material with a higher  conduction band minimum  than that of ZnSe, which can be achieved using MgSe. The relative position of the bands for this material is determined by the valence band offset between MgSe and ZnSe, which is assumed to be around 30\% \cite{puls1998}. With a band gap of 3.6 eV \cite{chadi1994}, this means that VBO=0.24 eV, and therefore the conduction band minimum of MgSe is around 0.5 eV higher than ZnSe. The band structure diagram of MoSe$_2$/hBN capped with MgSe/ZnSe is shown in Figure~\ref{panel_band_str}b. A thin layer of MgSe forms the I-type heterojunction with MoSe$_2$, acting as a barrier for the electrons and trapping them inside the MoSe$_2$. Photoluminescence measurements show that the addition of MgSe between ZnSe and MoSe$_2$ improves the intensity of the signal (Figure~\ref{panel_PL}e), which would be expected when changing the heterostructure from II-type to I-type.

The band diagram of the MoSe$_2$/MgSe/ZnSe structure can also explain the relative intensities between the lines in the spectrum. The positions of the most intense peaks concentrate close to the energy of the charge exciton for bare MoSe$_2$, but shifted towards higher energies, which is visible in Figure~\ref{panel_PL}f. Simultaneously we can observe much weaker peaks exhibiting a similar shift from the neutral exciton, which makes the two groups separated with energy similar to the difference between both neutral and charged excitons of MoSe$_2$ (around 30 meV). These observations indicate that the group of the strongest lines corresponds to the charged exciton of capped MoSe$_2$, while the second group is related to the neutral exciton. 

In all observed spectra, the strongest line is identified as the charged exciton, which can be explained by the imbalance of the carriers within the MoSe$_2$ layers. The MgSe layer inside the cap has around 10 nm thickness, therefore electrons in the conduction band may still escape to the barrier by tunneling through MgSe. Moreover, due to the inhomogeneity of the capping material visible in Figure~\ref{panel_AFM}b, the thickness of layers may fluctuate, therefore tunneling can be more probable in the region with a thinner MgSe layer, increasing the imbalance of carriers and, consequently, the relative intensity of the lines.

The photoluminescence spectra of MoSe$_2$ capped with MgSe/ZnSe can exhibit up to two additional lines, indicating splitting of the excitons. The main and most common type of these lines is located in a lower energy range than the charged exciton and can be easily distinguished because charged excitons are always present in the spectrum (Figure~\ref{panel_PL}f). The second type has energies between neutral and charged excitons. These lines are observed only in the spectra containing 4 lines, therefore, they visibly differ from the other groups. Both groups of exciton splittings are located closer to the charged exciton, however, the energy gap between them is similar to that between the neutral and charged excitons in MoSe$_2$. Accordingly, while the group of the lowest energy exhibits a splitting of charged exciton, the second group originates from the neutral exciton.

The capping material greatly influences the shape of the photoluminescence of MoSe$_2$, causing shifts and splittings of the lines. One of the possible explanations could be a strain within the MoSe$_2$ originating from the MgSe cap. Strain changes the position of atoms inside the material, which affects a band structure and can modify the width of the band gap. For higher strain, it is possible that the extrema of the valence/conduction band could change from $K$ to other points of the k-space, which would change the band gap to indirect and result in the quenching of photoluminescence.

To investigate the strain in our samples, we perform Raman spectroscopy, from which we obtained a small shift of the E$_{1\text{A}}$ line, as presented in Figure~\ref{panel_raman}b, with a value of around 0.26 cm$^{-1}$. Assuming the relation between the line shift and the applied strain being 10 cm$^{-1}$ per 1\% \cite{horzum2013}, this would result in a tensile strain of around $2.6\times10^{-2}$\%. In the literature, the exciton shifts related to strain differ between 27 meV and 42 meV in higher energies per 1\% \cite{cheng2020,island2016,liang2017}, therefore, the strain in the capped MoSe$_2$ could cause a shift of around 1.1 meV. The estimated value is too low to fully explain the difference in the energy of MoSe$_2$ covered with MgSe/ZnSe, however, it cannot be fully neglected.

Another effect that may cause changes in the position of the excitons could be a change in the mean dielectric constant of the surrounding materials. Since the monolayer MoSe$_2$ has a thickness of a few atoms (around 0.7 nm \cite{pacuski2020}), the dielectric function of the surrounding material can affect the propagation of the electric field around the monolayer and influence the distribution of the potential induced by the charged carriers. 

In the literature, the classical coulomb potential is replaced by Rytova-Keldysh potential and using logarithmic approximation it is possible to construct an equation for the s-state excitons calculated in \cite{nguyen2022}:
\begin{dmath}
E_n=-\dfrac{25\kappa^2\hbar^2}{8\mu r_0^2}\left(\sqrt{n-\dfrac{1}{2}-2\sqrt{\dfrac{2\mu r_0 e^2}{5\kappa^2(4\pi\epsilon_0)\hbar^2}}}-\sqrt{n-\dfrac{1}{2}}\right)
\label{exciton}
\end{dmath}
In the equation \eqref{exciton} $\kappa$ is a mean of the dielectric constant of the materials below and above MoSe$_2$, $\mu$ is the effective mass of the exciton and $r_0=2\pi \alpha_{2D}$ with $\alpha_{2D}$ being the polarizability of the material. For further calculations for the MoSe$_2$ monolayer, we assume $\alpha_{2D}=8.461$ \r{A} \cite{kylanpaa2015}, which indicates $r_0=53.1$ nm. The effective masses of the electron and the light hole  are taken to be $m_e=0.55m_0$ and $m_{lh}= 0.59m_0$ \cite{kylanpaa2015}, where $m_0$ is the mass of the electron.

\begin{figure}[H]
\centering
\includegraphics[width=\linewidth]{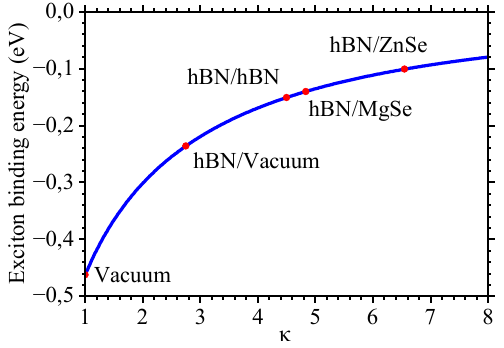}\\
\caption{Exciton binding energy dependence on the mean dielectric constant of the environment, drawn based on the equation \eqref{exciton}. Red points represents the values calculated for various couples of materials in the barrier for MoSe$_2$ -- vacuum, hBN, MgSe and ZnSe, in different configuratons.}
$\qquad$\\
\hrule width\linewidth \hfil\break
\label{panel_screening}
\end{figure}

To determine the binding energy of the excitons for different environments in their ground states, we use the equation \eqref{exciton} for different upper and lower materials. The materials we check the binding energy in MoSe$_2$ are hBN, ZnSe and MgSe, which have dielectric constants of 4.5 \cite{nguyen2022,van2018}, 8.6 \cite{adachi1991} and 5.2 \cite{drief2004}, respectively. The binding energy as a function of the mean dielectric function of the surroundings, with red dots related to the grown samples, is shown in Figure~\ref{panel_screening}. The binding energy of MoSe$_2$ laying on the hBN has a value of 236 meV, which is almost two times lower than for a freestanding layer. After covering MoSe$_2$ this value drops to 140.3 meV for MgSe and 100.9 meV for ZnSe. Consequently, we should observe a huge drop of the binding energy of around 96 meV after covering MoSe$_2$ with MgSe.

Such shifts of MoSe$_2$ excitons caused by the change of dielectric constant are not observed, both in the literature and in the experiment (as it is shown in Figure~\ref{panel_PL}). An example of a widely studied structure with a mean dielectric constant comparable to MgSe samples is MoSe$_2$ encapsulated with hBN. In such a structure, exciton lines do not shift significantly due to encapsulation \cite{wierzbowski2017}. In reality, the relationship between the exciton shift and the binding energy is much weaker due to the renormalization of the band gap caused by modifying the interaction between electrons in the bands \cite{ugeda2014}. Based on that, this effect should not play a crucial role in our samples.

Exciton shifts may also occur due to modification of carrier concentration in the MoSe$_2$ layer. The energy difference between neutral and charged excitons depends on the Fermi energy $E_F$ in the monolayer and the trion binding energy $E_b$ \cite{huard2000,mak2013, jadczak2017}:
\begin{equation}
E_X-E_{CX}=E_b+E_F,
\end{equation}
In the equation, the Fermi energy depends on the carrier concentration $n$, due to the definition of the Fermi wave vector for a 2D system $k_F=\sqrt{2\pi n}$ and an effective mass of the carrier $m^*$ \cite{huard2000}:
\begin{equation}
E_F=\frac{\hbar^2k_F^2}{2m^*}=\frac{\hbar^2\pi n}{m^*}
\label{energia fermiego}
\end{equation}
In case of MoSe$_2$, a typical carrier concentration is approximately $3.6\times10^{10}$~cm$^{-2}$ \cite{ross2013}, which gives the Fermi energy $E_F\approx 0.16$ meV. Consequently, the energy difference between excitons in MoSe$_2$ is mainly dependent on the trion binding energy. It has been shown for MoS$_2$, that $E_b$ is correlated to the non-equilibrium population of carriers in the material, formed due to the laser pumping during the PL experiment \cite{golovynskyi2021}.

In bare MoSe$_2$ grown on hBN, we calculate the mean $E_X-E_{CX}$ to be 30.6 meV, with fluctuations between 30 meV and 30.9 meV. After covering it with MgSe/ZnSe, the electrons from the conduction band can tunnel to the barrier, lowering the electron density inside a monolayer and inflicting changes in relative position of the excitons. The difference between the mean energies calculated for the groups of lines associated with neutral and charged excitons is estimated to be 30.1 meV, which is only 0.5 meV lower than for bare MoSe$_2$. Despite that, analyzing the difference between the excitons measured on separate spectra (Figure~\ref{panel_PL}c), the values may differ between 25.5 meV and 35.3 meV, therefore, these differences are significant at many spots in the sample. 

The Fermi energy, defined by equation \eqref{energia fermiego}, exhibits only positive values, therefore, its change cannot explain a few meV decrease of $E_X-E_{CX}$ in capped MoSe$_2$. This indicates that trion binding energy is crucial for the energy difference between excitons and that the non-equilibrium population of carriers changes significantly in relation to bare MoSe$_2$. The fluctuation of $E_X-E_{CX}$ can be explained by the inhomogeneity of the cap visible on AFM scans (Figure~\ref{panel_AFM}). It could be the cause for an increase of the $E_X-E_{CX}$, as defects in the cap, visible in Figure~\ref{panel_AFM}b, could affect the potential in MoSe$_2$ and locally increase the carrier concentration.

 The MgSe/ZnSe cap may also directly influence the band structure of the monolayer, changing the optical response of the material. An example of such an influence could be moiré lattices, which are formed by introducing additional periodic potential into the TMD, resulting in the formation of new basic cells and, in consequence, new band structure affecting photoluminescence from the monolayer. Such a lattices has been observed in various 2D homo- and heterostructures \cite{cee1995,trambly2010,kang2013}, but also in 2D/3D heterojunctions, like graphene grown on rhutenium \cite{sutter2008}, nickel \cite{murata2010}, iridium \cite{busse2011} or copper \cite{gao2010}, as well as for MoS$_2$ covered with gold \cite{reidy2021}. However, a moiré lattice requires a structure with enough size to contain many supercells of a few nanometers each. Since the MgSe/ZnSe cap exhibits a polycrystalline structure composed of many small grains (Figure~\ref{panel_AFM}b), obtaining a well visible, homogeneous signal from the moiré lattice formed at the MoSe$_2$/MgSe junction is hardly possible.

The high inhomogeneity of the capping material can also cause local changes in the band structure, forming the in-plane junction inside the MoSe$_2$ monolayer. The grains in the capping material are much smaller than the MoSe$_2$ flakes on hBN, so the grains could affect just a part of the flake, changing the Fermi level and the relative position of the bands in relation to the bare MoSe$_2$. Consequently, the photoluminescence spectrum could be a superposition of the signal from MoSe$_2$, with a different strength of the influence of the barrier, as well as from the junction between those regions. A similar effect is described by Joshi et. al. \cite{joshi2020}, where the signal from the MoSe$_2$/NbSe$_2$ heterostructure exhibits an additional line below the energy of charged exciton at the edges and the bubbles inside the structure. Considering the inhomogeneity of the capping material in the vicinity of the MoSe$_2$ flakes, this effect is suspected to cause the formation of additional excitonic lines in MoSe$_2$/MgSe/ZnSe.

\section{Conclusions}
We have performed the growth of novel heterostructures consisting of 2D materials (hBN, MoSe$_2$) and II-VI semiconductors - MgSe and ZnSe. In these structures, the photoluminescence originates from the region at the junction of materials with different dimensionality, which allowed to study the interactions between MoSe$_2$ and the 3D barrier by analising changes of the signal. 

Before optical studies, we verified that the MoSe$_2$ layer remains undamaged when covered with ZnSe. We have found that it is possible to remove ZnSe by annealing at high temperature and selenium-rich conditions, simultaneously retrieving the characteristic photoluminescence of MoSe$_2$. Hence, ZnSe can be used as a protective layer for MoSe$_2$, isolating it from the surrounding.

Low temperature photoluminescence measurements for ZnSe and MgSe capping materials revealed a significant decrease in the PL signal of approximately an order of magnitude compared to bare MoSe$_2$ on hBN. Furthermore, an additional MgSe layer between MoSe$_2$ and ZnSe improves the intensity of the signal, thus allowing for a statistical analysis of the spectrum. Observed excitonic lines were shifted both to higher and lower energies. The spectra may exhibit up to two additional lines, depending on the spot on the sample. 

We discussed the possible effects that may lead to changes in the photoluminescence in our samples. The decreasing photoluminescence signal was assigned to an unfavorable alignment of the bands within the heterostructure, lowering the possibility of carrier recombination. The  shift of excitonic lines can be caused by strain, changes in dielectric function, and carrier concentration in MoSe$_2$. The observed splittings may result from the influence of the barrier on the band structure of MoSe$_2$ and possible formation of the in-plane junction in the monolayer caused by the inhomogeneity of the cap, confirmed by the AFM scans.

\section*{Acknowledgement}
\noindent We acknowledge the financial support from the National Science Centre, Poland, project no. 2021/41/B/ST3/04183.

K.W. and T.T. acknowledge support from  JSPS KAKENHI, Japan (grant numbers 21H05233 and 23H02052) and the World Premier International Research Center Initiative (WPI), MEXT, Japan.

\printbibliography

\end{multicols*}

\end{document}